\documentclass[11pt]{article}
\usepackage[letterpaper,margin=1in]{geometry}
\usepackage[utf8]{inputenc}
\usepackage[T1]{fontenc}
\usepackage{lmodern,microtype}
\usepackage{amsmath,amssymb,amsthm,mathtools,mathrsfs}
\usepackage[dvipsnames]{xcolor}
\usepackage{hyperref}
\hypersetup{colorlinks=true,linkcolor=MidnightBlue,citecolor=MidnightBlue,
urlcolor=MidnightBlue,pdftitle={Mutual information and the global index for conformal nets},
pdfauthor={Feng Xu}}
\newtheorem{theorem}{Theorem}[section]
\newtheorem{maintheorem}{Theorem}[section]
\newtheorem{lemma}[theorem]{Lemma}
\newtheorem{proposition}[theorem]{Proposition}
\newtheorem{corollary}[theorem]{Corollary}
\theoremstyle{remark}

\newcommand{\A}{\mathcal A}

\newcommand{\V}{\mathcal V}
\newcommand{\Hh}{\mathcal H}
\newcommand{\MI}{I}
\newcommand{\Tr}{\operatorname{Tr}}
\newcommand{\Ad}{\operatorname{Ad}}

\newcommand{\Dom}{\operatorname{Dom}}
\newcommand{\ve}{\varepsilon}

\newcommand{\HS}{\mathrm{HS}}

\title{Mutual information and the global index for conformal nets}
\author{{\sc Feng Xu}\\
Department of Mathematics\\
University of California at Riverside}
\date{}
\begin{document}
\maketitle

\begin{abstract}
How strongly are two regions of a quantum field theory correlated?
For conformal nets, we answer this with two general results on the
vacuum mutual information of two intervals.  First, the mutual
information of two separated intervals is finite for every conformal
net, and it is bounded in terms of the conformal partition function.
Second, for a completely rational net, we establish a two-interval
identity that ties the mutual informations of complementary intervals
to the central charge, the global index and a canonical conditional
expectation.  Along the way we pin down the finite term that survives
when two intervals come together, and we use it to build a finite
extension of mutual information to overlapping intervals.
\end{abstract}
\section{Introduction}

How strongly are two regions of a quantum field theory correlated?
Vacuum mutual information gives a precise answer, and for conformal
nets it carries more structure than one might expect: both the central
charge and the global index leave their fingerprints on it.  This
paper grew out of the open problems on relative entropy and conformal
nets posed in my ICM article \cite{XuICM}; here we solve Problems 1, 2 
and 4 from that list.  The first result shows that vacuum mutual
information is finite for every conformal net.  The second is a
general two-interval identity that connects complementary mutual
informations to the central charge and the global index, and it also
explains what happens in the singular limit where two intervals meet.
In this way the paper extends \cite{X20}, where the same identity was
established for important classes of nets, including nets related to
free fermions by finite-index inclusions, as well as lattice nets.

We work with the standard notion of a conformal net: $\A$ is an
irreducible, local, positive-energy, diffeomorphism-covariant net on
$S^1$, acting in its vacuum representation; see Section 2 of
\cite{XuICM} for the definitions and the basic properties that we use.
We denote the vacuum vector by $\Omega$, the vacuum state by
$\omega$, the conformal Hamiltonian by $L_0$, and the central charge
by $c$.  If $E$ is a finite union of intervals, $\A(E)$ denotes the
von Neumann algebra generated by the algebras of its components, and
$E'$ denotes the interior of the complement in $S^1$.  We write
$\omega_E$ for the restriction of $\omega$ to $\A(E)$.  We use Haag
duality and the split property in their standard form for conformal
nets; see again Section 2 of \cite{XuICM}.  In particular, if $E$ and
$F$ are disjoint, the split property gives a normal product state
$\omega_E\otimes\omega_F$ on $\A(E)\vee\A(F)$.

We write $S_M(\varphi\Vert\psi)$ for Araki relative entropy of two
normal states on a von Neumann algebra $M$ and suppress the subscript
when the algebra is clear.  For faithful density matrices this agrees
with $\operatorname{Tr}\rho(\log\rho-\log\sigma)$.  Thus
\[
 I_\A(E:F)=S_{\A(E)\vee\A(F)}
       (\omega\Vert\omega_E\otimes\omega_F).
\]

For $a<b<c_0<d$ in a real-line chart of $S^1$, put
\[
 x=\frac{(b-a)(d-c_0)}{(c_0-a)(d-b)},
 \qquad I_\A(x)=I_\A((a,b):(c_0,d)).
\]
In these terms, $x\downarrow0$ is the limit in which the two intervals
drift apart, and $x\uparrow1$ is the limit in which they meet.

We will also need the quantities
\[
s(x)=2\operatorname{arcosh}(x^{-1/2}),\qquad
Z_\A(t)=\operatorname{Tr}e^{-tL_0}.
\]
\begin{maintheorem}\label{th:finite}
For every conformal net and $0<x<1$,
\[
0\le I_\A(x)\le\log Z_\A(2s(x))<\infty.\label{eq:thermalbound}
\]
Mutual information is
finite for all separated finite unions.  If the net is nontrivial and
$h_*$ is the lowest positive eigenvalue of $L_0$, then
\[
I_\A(x)=O(x^{2h_*})\qquad(x\downarrow0).
\]
\end{maintheorem}

The proof rests on a simple idea.  For two separated intervals, the
modular operator yields a Hilbert--Schmidt operator whose norm controls
the relative entropy of finite-dimensional approximations.  The
geometric annulus construction of Buchholz, D'Antoni and Longo computes
that norm exactly, and the trace-class theorem of Henriques and Tener
guarantees that it is finite.  Monotonicity then carries the bound over
to the local algebras.  For the reader's convenience, the appendix
walks through the rotation-averaging step in the Henriques--Tener
argument.

The second result concerns complementary intervals.  We call $\A$
completely rational when the two-interval inclusion
$\A(E)\subset\A(E')'$ has finite Jones index; this is the usual
notion of complete rationality for conformal nets, and the index is
independent of the choice of the two-interval set $E$ (see Section 2
of \cite{XuICM}).  We denote it by $\mu$.  For a two-interval set
$E$, let $\mathsf E_E:\A(E')'\to\A(E)$ be the normalized minimal
conditional expectation and put
\[
H_\A(x)=S_{\A(E')'}(\omega\Vert\omega\circ\mathsf E_E).
\]
The complementary two-interval configuration has cross ratio $1-x$.

\begin{maintheorem}\label{th:duality}
For every completely rational conformal net and $0<x<1$,
\[
I_\A(1-x)-I_\A(x)-\frac c6\log\frac{1-x}{x}
=H_\A(x)-\frac12\log\mu.\label{eq:duality}
\]
\end{maintheorem}

Before this paper, the identity was known for nets related to free
fermions by finite-index inclusions and for lattice nets; the theorem
is the general statement asked for in Problem 4 of \cite{XuICM}.  The
key move in the proof is to trade the vacuum, whose two-interval
modular flow is not geometric, for product states whose modular action
is geometric.  Their spatial derivative reduces the entropy difference
to one-interval terms plus the relative entropy of the canonical
expectation.  The one-interval terms depend only on the Virasoro vacuum
representation and are linear in the central charge, and the rank-one
lattice case then fixes the one remaining geometric term.  The constant
involving the global index comes from the contraction limit of the
canonical expectation.

The identity also tells us what happens when two intervals meet: the
logarithmic divergence is universal, and the finite term that remains
contains $-\frac12\log\mu$, so the global index is visible even in
this singular limit.  Cancelling the same endpoint divergences then
gives a finite extension of mutual information to overlapping
intervals.

The paper is organized as follows.  Section~\ref{sec:finiteness}
proves the finiteness theorem, Section~\ref{sec:duality} proves the
two-interval identity, and Section~\ref{sec:sewing} turns to the
singular limits and to overlapping intervals.  The appendix is
expository: it recalls how the trace-class theorem of Henriques and
Tener is obtained.

\section{Finiteness of mutual information}\label{sec:finiteness}

We begin with a finite-dimensional estimate, whose job is to turn the
modular embedding associated with two separated intervals into an
entropy bound.  Once we have it, monotonicity carries the result over
to the local algebras.

\subsection{Compression of a modular embedding}

Let $M$ be a von Neumann algebra with cyclic and separating vector $\Omega$.
We use the standard Tomita--Takesaki notation $\Delta_M$ for its
modular operator; see, for example, the preliminaries of \cite{X20}.  If $P\subset M$ is a finite-dimensional unital subalgebra, we use the restricted state on $P$ and denote its GNS Hilbert space by $\Hh_P$ and its modular operator by $\Delta_P$.  The map
\[
V_P(a\Omega_P)=a\Omega
\]
is an isometry. Denote the modular operators by $\Delta_M$ and $\Delta_P$.

\begin{lemma}\label{lem:compression}
The map
\[
W_P=\Delta_M^{1/4}V_P\Delta_P^{-1/4}:\Hh_P\longrightarrow\Hh
\]
is a contraction. Moreover, if $j_P(a)=\Delta_P^{1/4}a\Omega_P$, then
\[
W_Pj_P(a)=\Delta_M^{1/4}a\Omega.
\]
\end{lemma}

\begin{proof}
The idea is that restricting to a finite-dimensional subalgebra cannot
increase the relevant modular norm, which is exactly what lets us
compare the finite-dimensional relative entropy with the
Hilbert--Schmidt norm of the modular embedding.  The Tomita operators satisfy $S_MV_P=V_PS_P$ on the finite-dimensional GNS space. Hence
\[
\|\Delta_M^{1/2}V_P\xi\|^2
=\|S_MV_P\xi\|^2
=\|S_P\xi\|^2
=\|\Delta_P^{1/2}\xi\|^2.
\]
Thus $V_P^*\Delta_MV_P=\Delta_P$ as quadratic forms. Operator concavity of the square root gives
\[
V_P^*\Delta_M^{1/2}V_P\le\Delta_P^{1/2}.
\]
For unbounded $\Delta_M$ one first uses bounded spectral truncations
and then passes to the limit in the quadratic forms.  Conjugating by
$\Delta_P^{-1/4}$ gives $W_P^*W_P\le1$.
\end{proof}

We now apply the lemma to two separated intervals.  Put $K=J'$, so
that $I\Subset K$.  Haag duality for conformal nets gives
$\A(J)'=\A(K)$, and hence the modular operators satisfy
$\Delta_J=\Delta_K^{-1}$.  We use the inner distance $\ell(K,I)$ of Buchholz--D'Antoni--Longo: if a M\"obius transformation sends the nested pair $(K,I)$ to $((-1,1),(-r,r))$, then $\ell(K,I)=\log(r^{-1})$.  This is independent of the chosen transformation.  We consider the bounded closure
\begin{equation}\label{eq:T}
T=\overline{\Delta_K^{1/4}\Delta_I^{-1/4}}.
\end{equation}
The geometric representation-theoretic identity of Buchholz, D'Antoni and Longo \cite[Proposition 3.1]{BDL} gives
\begin{equation}\label{eq:THS}
\|T\|_{\HS}^2=\Tr e^{-2sL_0},\qquad s=\ell(K,I).
\end{equation}
Indeed, after a M\"obius transformation, $T=e^{-sL_0}U$ for a unitary $U$.

We take finite-dimensional subalgebras $P\subset\A(I)$ and $Q\subset\A(J)$, and form their contractions $W_P,W_Q$. For $a\in P,b\in Q$,
\begin{align*}
\langle j_Q(b^*),W_Q^*TW_Pj_P(a)\rangle
&=\langle\Delta_J^{1/4}b^*\Omega,
                    \Delta_J^{-1/4}a\Omega\rangle\\
&=\omega(ab).
\end{align*}
The domain assertions follow from the standard modular-domain
relations for localized operators.  We put $C_{P,Q}=W_Q^*TW_P$.

\subsection{The finite-dimensional entropy estimate}

Let $\rho$ be the density matrix of the restricted joint state and $\sigma=\rho_P\otimes\rho_Q$ the product of its marginals. In the Hilbert--Schmidt realization of the two GNS spaces,
\[
j_P(a)=\rho_P^{1/4}a\rho_P^{1/4},\qquad
j_Q(b)=\rho_Q^{1/4}b\rho_Q^{1/4}.
\]
The preceding pairing identifies the matrix of $C_{P,Q}$ with a rearrangement of the entries of
\[
R=\sigma^{-1/4}\rho\sigma^{-1/4}.
\]
For example, matrix units give $(C_{P,Q}E_{ij})_{lk}=R_{jl,ik}$. Therefore
\begin{equation}\label{eq:realignment}
\|C_{P,Q}\|_{\HS}^2=\Tr R^2.
\end{equation}
The same calculation applies blockwise if the finite-dimensional
algebras have centers.  The restricted vacuum states are faithful.

Monotonicity in the order of the sandwiched R\'enyi relative entropy, with its limit at order one, gives \cite[Theorems 5 and 7]{ML}
\[
S(\rho\Vert\sigma)\le
\log\Tr(\sigma^{-1/4}\rho\sigma^{-1/4})^2.
\]
Using \eqref{eq:realignment}, Lemma~\ref{lem:compression}, and the ideal property of the Hilbert--Schmidt norm,
\begin{equation}\label{eq:finitebound}
S(\rho\Vert\sigma)
\le\log\|W_Q^*TW_P\|_{\HS}^2
\le\log\|T\|_{\HS}^2.
\end{equation}

To pass to the local algebras, choose intervals
$I_n\Subset I_{n+1}$ increasing to $I$. Split gives type I factors
$\A(I_n)\subset N_n\subset\A(I_{n+1})$. They form an increasing
sequence whose union generates $\A(I)$. Each $N_n$ has an increasing
finite-dimensional unital exhaustion, obtained from finite-rank
matrix corners and scalars on their complements. Do the same in $J$.
Kosaki's variational formula \cite[Theorem~3.2]{Kosaki} gives
continuity of relative entropy along increasing algebras: each
finitely-valued competitor in their union belongs to one algebra.
We apply this first inside the type I factors and then to their
increasing unions. The restricted product states remain the products
of the restricted marginals. Passing to the limit in
\eqref{eq:finitebound} proves
\[
\MI_\A(I:J)\le\log Z_\A(2\ell(J',I)).
\]
If $K=(-1,1)$ and $I=(-r,r)$, then $\ell(K,I)=\log(1/r)$ and the cross ratio of $I$ and $K'$ is $x=4r/(1+r)^2$. Solving for $r$ gives $r=\varrho(x)$, proving \eqref{eq:thermalbound}. The trace-class result is proved in \cite[Theorem~4.1]{HT26}.

\subsection{Finite unions and the separation limit}

For pairwise separated components $I_1,\ldots,I_n$, set
\[
T_\A(I_1\cup\cdots\cup I_n)
=S\!\left(\omega\,\middle\Vert\,\bigotimes_{j=1}^n\omega_{I_j}\right).
\]
The product-state chain rule gives
\begin{equation}\label{eq:totalchain}
T_\A(I_1\cup\cdots\cup I_n)
=\sum_{j=2}^n\MI_\A(I_1\cup\cdots\cup I_{j-1}:I_j).
\end{equation}
For each summand, enclose the first argument in a connected interval separated from $I_j$. Monotonicity and \eqref{eq:thermalbound} make each summand finite. If $E,F$ partition the components, another application of the chain rule yields
\begin{equation}\label{eq:partitionchain}
\MI_\A(E:F)=T_\A(E\cup F)-T_\A(E)-T_\A(F)<\infty.
\end{equation}

Vacuum uniqueness and the trace-class property give a one-dimensional zero eigenspace and a positive gap $h_*$ for a nontrivial net. We fix $s_0>0$. For $s\ge s_0$,
\[
Z_\A(2s)-1
\le e^{-2(s-s_0)h_*}\bigl(Z_\A(2s_0)-1\bigr).
\]
Since $\varrho(x)=x/4+O(x^2)$ and $\log(1+u)\le u$, this proves Theorem~\ref{th:finite}. In particular, mutual information tends to zero in the separation limit.

\section{Two-interval duality}\label{sec:duality}

We now come to the heart of the paper.  The difficulty is that the
vacuum modular flow for two intervals is not geometric.  Our way around
it is to replace the vacuum, temporarily, by product states whose
modular flow is geometric; a spatial derivative then lets us compare
the two complementary configurations.
\subsection{Entropy balance and component states}

The next identity is a standard consequence of the spatial-derivative
formalism, closely related to Proposition~2.4 in \cite{X20}.  We
include the argument because the precise domain condition on the
spatial logarithm matters for the application below.

\begin{lemma}\label{lem:balance}
Let $M$ act standardly on a Hilbert space $H$, and let $\Omega$ be a unit
cyclic and separating vector.  We write $\omega$ for its vector state
on $M$ and $\omega'$ for the corresponding vector state on the
commutant $M'$.  We use $d\psi/d\chi$ for Connes' spatial
Radon--Nikodym derivative of a faithful normal state $\psi$ on $M$
with respect to a faithful normal state $\chi$ on $M'$.  Suppose
\[
S_M(\omega\Vert\psi)<\infty,\qquad
S_{M'}(\omega'\Vert\chi)<\infty,\qquad
\Omega\in\Dom\log(d\psi/d\chi).
\]
Then
\begin{equation}\label{eq:balance}
S_M(\omega\Vert\psi)-S_{M'}(\omega'\Vert\chi)
=-\langle\Omega,\log(d\psi/d\chi)\Omega\rangle.
\end{equation}
\end{lemma}

\begin{proof}
Put $\Delta_0=d\omega/d\omega'$, $A_0=\log(d\psi/d\omega')$,
and $B_0=\log(d\chi/d\omega)$.  We first note why these logarithms
are integrable in the vacuum vector.  Their positive parts are
controlled by $\log^+r\le r$, while
\begin{equation*}
\langle e^{A_0}\rangle_\Omega=\psi(1)=1,\qquad
\langle e^{B_0}\rangle_\Omega=\chi(1)=1.
\end{equation*}
The assumed finiteness of the two relative entropies then controls the
negative parts as well.

We can now use the Connes cocycles.  They satisfy
\begin{align*}
q_t&=[D\psi:D\omega]_t=e^{itA_0}\Delta_0^{-it}\in M,\\
r_t&=[D\chi:D\omega']_{-t}=e^{-itB_0}\Delta_0^{-it}\in M',\\
(d\psi/d\chi)^{it}&=q_tr_t\Delta_0^{it}.
\end{align*}
As $\Delta_0^{it}\Omega=\Omega$, the expectation of the last expression is the sum of the two individual first-order terms and a remainder
$\langle(q_t^*-1)\Omega,(r_t-1)\Omega\rangle$.
The only delicate point is the mixed term, which we control by
Cauchy--Schwarz, using
$\frac{|e^{it\lambda}-1|^2}{|t|}\le2|\lambda|$.
Dominated convergence then shows that the mixed term is $o(|t|)$.
We may therefore differentiate the scalar expectation at $t=0$ and obtain
$\langle\log(d\psi/d\chi)\rangle_\Omega=\langle A_0\rangle_\Omega-\langle B_0\rangle_\Omega=-S_M(\omega\Vert\psi)+S_{M'}(\omega'\Vert\chi)$.
Only the first absolute spectral moments of $A_0$ and $B_0$ enter this argument.
\end{proof}

For a proper interval $K$ (that is, a nonempty nondense open interval)
and a smooth diffeomorphism $\gamma$ of $S^1$, set
\[
 s_\A(K,\gamma)
 =S_{\A(K)}(\omega\Vert\omega\circ\Ad U(\gamma)).
\]
We shall only need its dependence on the central charge.

\begin{lemma}\label{lem:virasoro-component}
The quantity $s_\A(K,\gamma)$ is finite and equals
$c\,s_{\mathrm{Vir}_1}(K,\gamma)$.
\end{lemma}
\begin{proof}
We can postcompose $\gamma$ with a M\"obius map carrying $\gamma(K)$ to
$K$.  This does not change the vacuum state.  The resulting map fixes
the endpoints of $K$.  We can then choose a smooth diffeomorphism $h$
supported in a larger proper interval $L$, agreeing with the resulting
map near $\overline K$.  We can interpolate positive derivatives on the
two transition intervals and choose their integrals so that the endpoint
values agree.  If $u=U(h)^*$, then $u\in\A(L)$, and monotonicity gives
\begin{equation}\label{eq:localfinite}
 s_\A(K,\gamma)
 \le -\langle u\Omega,\log\Delta_L\,u\Omega\rangle<\infty.
\end{equation}
The last inequality is proved as follows: Bisognano--Wichmann identifies $\log\Delta_L$ with a M\"obius
generator.  By Carpi \cite[Appendix~A, especially Theorem~A.2]{Carpi04},
the positive-energy vacuum representation integrates to the projective
representation of $\operatorname{Diff}^+(S^1)$.  Since $\Omega$ is a smooth
vector, its image under a smooth diffeomorphism is again smooth; in
particular $U(h)^*\Omega\in C^\infty(L_0)$.

Let $\V\subset\A$ be the stress-tensor subnet and let $P$ project
onto its vacuum space. The vacuum modular group of $\A(K)$ is
geometric and preserves $\V(K)$. Takesaki's theorem therefore gives
the vacuum-preserving conditional expectation
$E_K:\A(K)\to\V(K)$ satisfies $E_K(a)P=PaP$. Both $\Omega$ and
$U(\gamma)^*\Omega$ lie in $P\Hh$, so both states are invariant
under $E_K$. Monotonicity for the inclusion and for the expectation
gives
\begin{equation}\label{eq:virreduce}
 s_\A(K,\gamma)=s_{\mathrm{Vir}_c}(K,\gamma).
\end{equation}
Thus the two states are completely determined by their restrictions
to the Virasoro vacuum space, and no information is lost in passing
to the subnet.  This gives \eqref{eq:virreduce}; the separation of
$\Omega$ is what ensures that the compression is faithful.

For fixed $K$ and $\gamma$, write the common value as $s(c)$.  Tensor
products of Virasoro nets give
\[
s(c_1+c_2)=s(c_1)+s(c_2).
\]
It remains to see that this additive function is linear.  Unitary Virasoro nets exist for every $c\ge1$; see
\cite[Section~2.2]{KL04}.  If
$c\ge1$, choose integers $m_n$ and remainders $r_n$ so that
\[
nc=m_n+r_n,\qquad m_n\in\mathbb N,\quad 1\le r_n<2.
\]
Since $3-r_n\in(1,2]$, positivity and additivity give
\[
0\le s(r_n)\le s(3-r_n)+s(r_n)=s(3)=3s(1).
\]
Hence
\[
ns(c)=m_ns(1)+s(r_n),
\]
and division by $n$ gives $s(c)=cs(1)$ as $n\to\infty$.  If
$0<c<1$, choose $n$ with $nc\ge1$.  Additivity gives
$s(nc)=ns(c)$, while the result just proved gives
$s(nc)=nc\,s(1)$.  Thus the same formula holds for every $c>0$;
the case $c=0$ is immediate.
\end{proof}
\subsection{The normalized geometric spatial derivative}

We next pin down the normalization of the spatial derivative, which is
exactly where the global index enters.  We begin with a symmetric
configuration, in which a rotation exchanges the two components and
their complements.

For a symmetric two-interval
$E=\{z:z^2\in I\}$, let $\phi_E$ be the product of the states
\[
\phi_k=\omega\circ\Ad U(\gamma_k),\qquad
\gamma_k(z)=z^2\quad\hbox{on the $k$th component}.
\]
Define $\phi_{E'}$ by the same prescription on the complementary components and put $\widehat\phi_E=\phi_E\circ\mathsf E_E$. These are normalized faithful normal states.

Here $\Lambda_I(t)$ denotes the one-parameter M\"obius dilation subgroup
which preserves $I$, and $U^{(2)}$ denotes its lift under the two-fold
covering map $z\mapsto z^2$.  We write $D_I^{(2)}$ for the self-adjoint
generator normalized by
$U^{(2)}(\Lambda_I(t))=e^{itD_I^{(2)}}$.  We then put
$V(t)=U^{(2)}(\Lambda_I(-2\pi t))=e^{-2\pi itD_I^{(2)}}$. The product-state modular groups are $\Ad V(t)$ on $\A(E)$ and $\Ad V(-t)$ on $\A(E')$. This follows component by component from Bisognano--Wichmann and the power map; it is the geometric product-state construction in \cite[Theorem 12 and Corollary 13]{KL} and \cite[Proposition 2]{LMR}.

We put $\delta_E=d\widehat\phi_E/d\phi_{E'}$. Its imaginary powers and
$V(t)$ implement the same automorphisms on both $\A(E)$ and
$\A(E')$. On $\A(E)$ this uses the modular restriction property of
a state composed with a conditional expectation. On the commutant
$\A(E')$, a spatial derivative implements the modular group with
parameter $-t$, which agrees with $\Ad V(t)$ here. Strong additivity
and irreducibility give
\[
\A(E)\vee\A(E')=B(\Hh).
\]
Consequently $\delta_E^{it}V(-t)$ is scalar, and for some real $k_E$,
\[
\log\delta_E=-2\pi D_I^{(2)}+k_E.
\]

We first take $I$ to be a semicircle. A rotation by $\pi/2$ exchanges $E$ and $E'$, transports their product states and expectations, and changes $D_I^{(2)}$ to its negative. Normalized dual expectations satisfy
\begin{equation}\label{eq:dualnormalized}
\frac{d(\phi_{E'}\circ\mathsf E_{E'})}{d\phi_E}
=\mu^{-1}\delta_E^{-1}.
\end{equation}
Indeed, the dual operator-valued weight of $\mathsf E_E$ is
$\mu\mathsf E_{E'}$; see the spatial-derivative identity preceding
\cite[Proposition~28]{KL}. Comparing \eqref{eq:dualnormalized}
with the rotated formula yields $k_E=-\frac12\log\mu$.

For a general $I$, choose a M\"obius map $g$ from the semicircle onto $I$ and its two-fold lift $\widetilde g$. The relation $z^2\circ\widetilde g=g\circ z^2$ and vacuum M\"obius invariance transport both canonical product states. The minimal expectations and spatial derivatives transport with them. Therefore
\begin{equation}\label{eq:spatial}
\log\frac{d\widehat\phi_E}{d\phi_{E'}}
=-2\pi D_I^{(2)}-\frac12\log\mu.
\end{equation}
The generator in this identity is normalized by the geometric Bisognano--Wichmann flow.

\begin{proof}[Proof of Theorem~\ref{th:duality}]
By M\"obius covariance, we may choose a convenient symmetric
configuration.  It is enough to consider
\[
 E_\alpha=(-\alpha,\alpha)\cup(\pi-\alpha,\pi+\alpha),
 \qquad 0<\alpha<\pi/2,
\]
in angular coordinates. Here $E_\alpha=\{z:z^2\in I\}$ for
$I=(-2\alpha,2\alpha)$, and $x=\sin^2\alpha$.
Two chain-rule identities are at work.  For the first, we apply the
conditional-expectation chain rule to $\mathsf E_E:\A(E')'\to\A(E)$,
which produces the term $H_\A(x)$.  We then use the product-state chain
rule on the two components of $E$, which gives the mutual-information
term $I_\A(x)$ and the two one-interval terms.  For the complementary
product state there is no conditional expectation, and the same
product-state chain rule gives the second identity.  Thus
\begin{align*}
 S_{\A(E')'}(\omega\Vert\widehat\phi_E)
 &=H_\A(x)+I_\A(x)+\sum_{k=1}^2s_\A(I_k,\gamma_k),\\
 S_{\A(E')}(\omega\Vert\phi_{E'})
 &=I_\A(1-x)+\sum_{k=1}^2s_\A(J_k,\gamma_k).
\end{align*}
All terms in these two identities are now finite.  The mutual
informations are finite by Theorem~\ref{th:finite}; the one-interval
terms are finite by Lemma~\ref{lem:virasoro-component}; and
$0\le H_\A(x)\le\log\mu$ follows from the index bound.  Moreover,
the logarithm in \eqref{eq:spatial} is a finite linear combination
of Virasoro modes and a scalar, so the vacuum belongs to its domain.
We can therefore apply Lemma~\ref{lem:balance}.  It gives
\begin{equation}\label{eq:geoterm}
 I_\A(1-x)-I_\A(x)
 =H_\A(x)-\frac12\log\mu+Q_c(x),
\end{equation}
where
\[
 Q_c(x)=\sum_ks_\A(I_k,\gamma_k)
       -\sum_ks_\A(J_k,\gamma_k)
       -2\pi\langle D_I^{(2)}\rangle_\Omega.
\]
The component terms are linear in $c$ by
Lemma~\ref{lem:virasoro-component}. The lifted modes
$L_0^{(2)}=L_0/2+c/16$ and $L_{\pm1}^{(2)}=L_{\pm2}/2$
show that the last vacuum expectation is also linear in $c$.
Thus $Q_c(x)=cQ_1(x)$.

We choose an even rank-one lattice net. It has central charge one,
and the duality identity holds for it by
\cite[Corollary~2.16]{X20}.
Comparison with \eqref{eq:geoterm}, already proved independently
of that identity, gives
$Q_1(x)=\frac16\log((1-x)/x)$. Substitution proves the theorem.
\end{proof}
\section{Singular limits and overlap}\label{sec:sewing}

We now let the two intervals meet and read off the singular behavior
from the duality identity.
\begin{corollary}\label{th:singular}
For a completely rational net and $a<b<d$,
\begin{equation}\label{eq:adjacent}
 I_\A((a,b-\varepsilon):(b,d))
 =\frac c6\log\frac{(b-a)(d-b)}{(d-a)\varepsilon}
       -\frac12\log\mu+o(1).
\end{equation}
For overlapping connected intervals $A=(a,c_0)$, $B=(b,d)$,
$a<b<c_0<d$, the conditional-mutual-information limit defined below is
\begin{equation}\label{eq:overlap}
 I_\A^{\mathrm{ext}}(A,B)
 =\frac c6\log\frac{(c_0-a)(d-b)}{(d-a)(c_0-b)}.
\end{equation}
More generally, on the finite-union domain specified below,
\begin{equation}\label{eq:coboundary}
 I_\A^{\mathrm{ext}}(A,B)
 =G_\A(A)+G_\A(B)-G_\A(A\cup B)-G_\A(A\cap B).
\end{equation}
The limit is independent of the cofinal inner exhaustions of the
two outer regions, with their common region fixed. It is symmetric,
nonnegative and M\"obius invariant.
\end{corollary}

\subsection{The constant in the adjoining limit}

The contraction theorem for the canonical expectation gives
\begin{equation}\label{eq:Hlimit}
\lim_{x\uparrow1}H_\A(x)=\log\mu
\end{equation}
\cite[Theorem~2.39]{X20}. It applies to completely rational nets and does not assume the duality identity being proved here. In the two-interval case the contracted region is connected, so the remaining expectation is the identity.

Rearranging \eqref{eq:duality} yields the exact expression
\begin{equation}\label{eq:adjremainder}
I_\A(x)=\frac c6\log\frac{x}{1-x}-\frac12\log\mu
+I_\A(1-x)+\bigl(\log\mu-H_\A(x)\bigr).
\end{equation}
The last two terms are nonnegative and tend to zero, by Theorem~\ref{th:finite} and \eqref{eq:Hlimit}. In particular the mutual-information contribution to the remainder is $O((1-x)^{2h_*})$.

For the pair in \eqref{eq:adjacent},
\[
x_\ve=\frac{(b-a-\ve)(d-b)}{(b-a)(d-b+\ve)},\qquad
1-x_\ve=\frac{\ve(d-a)}{(b-a)(d-b+\ve)}.
\]
Therefore $x_\ve/(1-x_\ve)=(b-a-\ve)(d-b)/(\ve(d-a))$. Equation~\eqref{eq:adjremainder} proves \eqref{eq:adjacent}, including its constant and $o(1)$ remainder.

\subsection{Overlapping connected intervals}

We fix $a<b<c_0<d$ and let
\[
X_\ve=(a,b-\ve),\qquad Y=(b,c_0),\qquad
Z_\delta=(c_0+\delta,d).
\]
At positive cutoffs define
\begin{equation}\label{eq:CMI}
C_{\ve,\delta}
=\MI_\A(X_\ve\cup Y:Z_\delta)-\MI_\A(Y:Z_\delta).
\end{equation}
This is finite and nonnegative. The product-state chain rule also writes it as
\[
C_{\ve,\delta}
=\MI_\A(X_\ve:Y\cup Z_\delta)-\MI_\A(X_\ve:Y).
\]
The two expressions show that $C_{\ve,\delta}$ is monotone as either
outer region increases.

For fixed $\delta>0$, strong additivity and increasing-algebra continuity give
\[
\lim_{\ve\downarrow0}C_{\ve,\delta}
=\MI_\A((a,c_0):Z_\delta)-\MI_\A((b,c_0):Z_\delta).
\]
Both terms on the right are finite. We apply the adjoining formula to each as $\delta\downarrow0$. Their logarithmic divergences and their $-\frac12\log\mu$ constants cancel, giving
\[
\lim_{\delta\downarrow0}\lim_{\ve\downarrow0}C_{\ve,\delta}
=\frac c6\log\frac{(c_0-a)(d-b)}{(d-a)(c_0-b)}.
\]
The family is increasing in both variables, so the iterated limit agrees
with the joint cofinal limit. This proves \eqref{eq:overlap} with an explicit cutoff-independence statement.

\subsection{Finite unions and a one-gap sewing lemma}

It remains to see why the same cancellation works for several
components.  We fix a real-line coordinate containing all intervals
under consideration.  For a finite union $E=\bigcup_{j=1}^n(a_j,b_j)$ with separated component closures, set
\begin{equation}\label{eq:G}
G_\A(E)=\sum_{j=1}^n\frac c6\log(b_j-a_j)-T_\A(E),
\qquad G_\A(\varnothing)=0.
\end{equation}
The connected-interval values and the partition identity
\eqref{eq:partitionchain} uniquely determine $G_\A$. They also
prove the coboundary identity for separated sets. We check its
compatibility with closing gaps.

\begin{lemma}[One-gap sewing]\label{lem:sewing}
Let $D=(u,w)$, $u<v<w$, $L_\ve=(u,v-\ve)$, and $R=(v,w)$. Let $E$ be a fixed finite union with closure separated from $\overline D$. Then
\begin{equation}\label{eq:sewing}
G_\A(E\cup L_\ve\cup R)
-\left(\frac c6\log\ve+\frac12\log\mu\right)
\longrightarrow G_\A(E\cup D).
\end{equation}
\end{lemma}

\begin{proof}
The idea is that the singular term comes entirely from closing the
small gap at $v$.  By the adjoining-interval formula,
\[
G_\A(L_\ve\cup R)
-\frac c6\log\ve-\frac12\log\mu
\longrightarrow \frac c6\log(w-u).
\]
Now keep the spectator set $E$ fixed.  For each $\ve>0$, the chain
rule gives
\[
G_\A(E\cup L_\ve\cup R)
=G_\A(E)+G_\A(L_\ve\cup R)
-\MI_\A(E:L_\ve\cup R).
\]
As $\ve\downarrow0$, the algebra generated by $L_\ve$ and $R$
increases to $\A(D)$ by strong additivity.  Hence the last mutual
information converges, by continuity of relative entropy along
increasing algebras, to $\MI_\A(E:D)$.  Substituting these two limits
into the preceding identity gives exactly \eqref{eq:sewing}.
\end{proof}

The cross-ratio asymptotic also applies when the gap is closed from
the right or from both sides: replace $\ve$ by the actual gap
length. The other endpoint lengths converge to positive constants.
We use this form of the lemma for general finite unions.

For the general overlap construction, take finite unions $A,B$ such that $A$, $B$, $A\cup B$ and $A\cap B$ are proper admissible finite unions (or empty where appropriate). Here admissible means that distinct nonempty components have disjoint closures. In particular, a merely touching pair such as $A=(a,b)$, $B=(b,d)$ is excluded: its union has a puncture and its mutual information diverges. Set
\[
X=\operatorname{int}(A\setminus B),\qquad Y=A\cap B,
\qquad Z=\operatorname{int}(B\setminus A).
\]
Exhaust $X$ and $Z$ from inside by finite unions $X_\ve,Z_\delta$ with closures separated from $Y$ and from each other. Here cofinal means increasing and cofinal among relatively compact
admissible subsets of the respective outer region. Keep $Y$ fixed
and use the analogue of \eqref{eq:CMI}. It is increasing in both outer regions. First exhaust $X$; strong additivity gives
\[
\MI_\A(A:Z_\delta)-\MI_\A(Y:Z_\delta)
=G_\A(A)+G_\A(Y\cup Z_\delta)
-G_\A(A\cup Z_\delta)-G_\A(Y).
\]
We can now close the remaining gaps one at a time.  At each step the
other components play the role of spectators, so Lemma~\ref{lem:sewing}
applies without change.  When a $Y$--$Z$ gap is closed, the singular
term $(c/6)\log(\text{gap})+\frac12\log\mu$ appears in the two
corresponding $G$ terms with opposite signs.  It therefore cancels.
After all gaps have been closed, the remaining terms are precisely
the four terms in \eqref{eq:coboundary}.

The monotonicity of the conditional mutual informations allows us to
replace the iterated limits by the joint cofinal limit.  This also
shows that the result does not depend on the particular inner
exhaustions.  Finally, the two equivalent conditional-information
expressions give symmetry and nonnegativity, while M\"obius covariance
passes directly to the limit.

\appendix
\section{Rotation averaging and the trace-class condition}
\label{sec:trace-class}

Let $\mathcal A$ be the conformal net of the introduction, with
vacuum Hilbert space $H$.  We write $\mathbb T=\mathbb R/2\pi\mathbb Z$
for the rotation group and $\mathbb D$ for the unit disc.  The
trace-class theorem of Henriques and Tener is a key input in the proof
of Theorem~\ref{th:finite}.  This appendix is expository and is
included for the reader's convenience: it explains the
rotation-averaging step in their sewing argument and shows why no prior
assumption on the multiplicities of the $L_0$-eigenspaces is needed.
The theorem itself, of course, is due to Henriques and Tener.

\begin{theorem}[{\cite[Theorem~4.1]{HT26}}]\label{thm:trace-class}
For every $\beta>0$, the operator $e^{-\beta L_0}$ is trace class.
\end{theorem}

We use this theorem only as an input in the proof of Theorem~\ref{th:finite}.
What remains is to see why the sewing construction applies to the
vacuum representation in the form we need.  The next lemmas supply
that part of the argument and make the dependence on the
Henriques--Tener result transparent.

We start from the automatic split property \cite{MTW}.

\begin{lemma}\label{lem:three-space-average}
Let $E_0,E_1,E_2$ be Banach spaces continuously and injectively
embedded in a Hilbert space $H$. Assume that every closed norm ball
of $E_2$ is closed in $H$. Let $U$ be a strongly continuous unitary
representation of $\mathbb T$ on $H$, with
\[
 U_tE_0\subset E_1,\qquad U_tE_1\subset E_2
 \qquad(t\in\mathbb T).
\]
Then $\sup_t\|U_t:E_0\to E_2\|<\infty$. The projection $P$ onto
$H^U$ maps $E_0$ boundedly into $E_2$.
\end{lemma}

\begin{proof}
Each fixed-angle map has closed graph, since the two Banach spaces
embed continuously in $H$. It is therefore bounded. Put
\[
 F_n=\{t:\|U_t:E_1\to E_2\|\le n\}.
\]
These closed sets cover $\mathbb T$. To check closedness, if
$t_j\to t$ with $t_j\in F_n$, then $U_{t_j}\xi\to U_t\xi$ in $H$
for every $\xi\in E_1$. The limit stays in the closed $E_2$-ball of
radius $n\|\xi\|_{E_1}$. By Baire's theorem, some $F_n$ contains a
nonempty open arc $J$. Choose $s_1,\ldots,s_r$ such that the
translates $J+s_j$ cover the circle. If $t-s_j\in J$, then
\[
 U_t=U_{t-s_j}U_{s_j}:E_0\longrightarrow E_1\longrightarrow E_2,
 \qquad
 \|U_t:E_0\to E_2\|
 \le n\max_j\|U_{s_j}:E_0\to E_1\|=:C.
\]
The normalized Riemann sums for $\int_{\mathbb T}U_t\xi\,dt$ lie in
the $E_2$-ball of radius $C\|\xi\|_{E_0}$. They converge in $H$ to
$P\xi$, which belongs to that ball by hypothesis.
\end{proof}

We first record the annulus operators needed to apply this lemma.
For smooth conformal discs $D'\subset D$, write
$Y_{D\setminus\mathring D'}:H_0(D')\to H_0(D)$ for the
univalent annulus operator of \cite[Section~4.4]{HT25b}. Thin
annuli, including the identity, are allowed. These maps preserve
the disc vacua, compose under sewing, intertwine the algebras on
common boundary intervals, and are injective with dense range.
We indicate why this construction does not require finite energy
multiplicities in advance.

\begin{lemma}\label{lem:vacuum-annulus-action}
The vacuum representation of $\mathcal A$ carries the annulus
action of \cite{HT25a}, with the preceding properties.
\end{lemma}

The annulus action follows from
\cite[Theorem~7.4]{HT25a}.  Because this theorem is so central here,
we spell out the direct-sum argument, which makes explicit where
positive energy is used and where finite multiplicities of the
$L_0$-eigenspaces are not needed.

\begin{proof}
First $H$ is separable. Indeed, we can choose a split type I factor
$\mathcal A(I_1)\subset N\subset\mathcal A(I_2)$. The vacuum is
cyclic and separating for $N$. In a decomposition
$H=K\otimes L$, $N=B(K)\otimes1$, its two Schmidt supports are
separable; separation and cyclicity make them all of $K$ and $L$.

The localized diffeomorphism algebra in $\mathcal A(I)$ restricts
faithfully and normally to the Virasoro vacuum subspace: its kernel
annihilates $\Omega$, which is separating for $\mathcal A(I)$.
Thus $H$ carries a locally normal representation $\rho$ of
$\mathrm{Vir}_c$. The inherited M\"obius implementation is positive
energy, has $U(2\pi)=1$, and is inner for $\rho(\mathrm{Vir}_c)$,
by fragmentation into localized diffeomorphisms. For $c=0$ the
Virasoro vacuum subnet is trivial, and faithfulness, fragmentation,
and vacuum uniqueness give $H=\mathbb C$. Otherwise
\cite[Propositions~2.1--2.2 and Appendix]{Carpi04} gives
\[
 H\cong\bigoplus_{h\in\mathbb N_0}H_{c,h}\otimes M_h,
 \qquad
 \rho_I\cong\bigoplus_h\rho_{h,I}\otimes1_{M_h},
\]
with arbitrary multiplicity spaces $M_h$.

Each $H_{c,h}$ has finite-dimensional grades, so
\cite[Theorems~5.5 and~6.4]{HT25a} supplies its annulus action
$\pi_{c,h}$. The bounds are uniform in $h$: for a bigon $B$
localized in $I$, \cite[Lemma~7.2]{HT25a} gives
\[
 \pi_{c,h}(B)=\rho_{h,I}(\pi_{c,0}(B)),
 \qquad \|\pi_{c,h}(B)\|\le\|\pi_{c,0}(B)\|.
\]
A fixed lifted annulus factors as $A=z\psi B_1B_2$, with $\psi$
a diffeomorphism and $B_j$ localized bigons
\cite[Lemma~7.3]{HT25a}. Hence
\[
 \sup_h\|\pi_{c,h}(A)\|
 \le |z|\,\|\pi_{c,0}(B_1)\|\,\|\pi_{c,0}(B_2)\|<\infty.
\]
The uniform estimate is the important point: it allows us to take
the direct sum over all multiplicity spaces and still obtain a bounded
operator on $H$.  Multiplication and adjoints then pass to the sum;
local factorization and normality of $\rho_I$ give continuity as in
\cite[Theorem~7.4]{HT25a}. Since $U(2\pi)=1$, the action descends
to the annulus extension used in \cite{HT25b}.

Univalent annuli preserve $\Omega$ on its Virasoro vacuum summand.
The localized bigon identity gives common-boundary equivariance.
The radial factorization of \cite[Lemma~4.15]{HT25b} proves
injectivity, and applying it to the adjoint proves dense range.
These are the inputs to the annulus and worm identities in
\cite[Sections~4.4--5]{HT25b}, which consequently apply on $H$.
\end{proof}

A \emph{regular star} is a Jordan region
\[
 \Sigma=D_3\setminus\operatorname{Int}_{D_3}(D_1\cup D_2),
\]
where $\operatorname{Int}_{D_3}$ denotes relative interior,
$D_1,D_2$ are disjoint smooth subdiscs of $D_3$,
$J_j=\partial D_j\cap\partial D_3$ are nonempty boundary intervals,
and the boundary of $\Sigma$ consists of four alternating incoming
and outgoing arcs meeting only at their endpoints. The decomposition
into incoming and outgoing arcs is part of the data of the star.
A \emph{presentation} is a choice of these discs inducing this
fixed decomposition; the incoming arcs are
$\partial D_1\cap\Sigma$ and $\partial D_2\cap\Sigma$.
We fix the ambient disc $\mathbb D$,
and, for a presentation with $D_3\subset\mathbb D$, put
\[
 \begin{split}
 K_\Sigma&=H_0(D_1)\otimes_2H_0(D_2),\qquad
 M_\Sigma=\mathcal A(J_1)\bar\otimes\mathcal A(J_2),\\
 \mathcal T_\Sigma&=\operatorname{Hom}_{M_\Sigma}
                        (K_\Sigma,H_0(D_3)),\qquad
 j_\Sigma(T)=Y_{\mathbb D\setminus\mathring D_3}T\Omega_{12},
 \end{split}
\]
where $\Omega_{12}=\Omega_{D_1}\otimes\Omega_{D_2}$.
Split makes the target representation of $M_\Sigma$ normal.
The source vacuum is cyclic and separating, so injectivity of the
annulus map makes $j_\Sigma$ injective. We give
$X(\Sigma)=j_\Sigma(\mathcal T_\Sigma)$ the transported operator norm.
It is a Banach space continuously embedded in $H$.

The fixed-presentation comparison in \cite[Lemma~3.4]{HT26} has
the form $T'=cV_3T(V_1^*\otimes1)$, with $V_j$ unitary and
$c\ne0$. Its annulus sewing identity identifies the corresponding
vectors. Thus the subspace $X(\Sigma)$ is independent of the
presentation. Rotating the domains gives
$X(e^{it}\Sigma)=e^{itL_0}X(\Sigma)$.

We shall also use fixed nesting. If
$\Sigma'\subset\mathring\Sigma$, the region between the two
Jordan boundaries is an annulus. Join their four corners by disjoint
smooth arcs in cyclic order, matching incoming arcs to incoming
arcs. At the inner endpoints use the common seams of a presentation
of $\Sigma'$; at the outer endpoints interpolate between the two
boundary graphs, which agree to infinite order at the end of a
common seam. The four resulting strips give presentations with
$D_j\subset D_j'$ and $D_3'\subset D_3$. For
$B=D_3\setminus\mathring D_3'$ and
$C_j=D_j'\setminus\mathring D_j$, the map
\[
 T\longmapsto Y_BT(Y_{C_1}\otimes_2Y_{C_2})
\]
intertwines $M_\Sigma$ and preserves the represented vector.
Consequently
\begin{equation}\label{eq:star-fixed-nesting}
 X(\Sigma')\subset X(\Sigma).
\end{equation}
This is the construction of \cite[Lemma~3.5(ii)]{HT26}. It also
applies when the outer star meets $\partial\mathbb D$, since its
final annulus may be the identity.

\begin{proposition}\label{prop:star-vacuum}
For every regular star $\Sigma\subset\mathbb D$ admitting a
presentation in $\mathbb D$, one has $\Omega\in X(\Sigma)$.
The corresponding rotation average exists in the weak operator
topology on the bounded intertwiners.
\end{proposition}

\begin{proof}
We first need two elementary facts about $X(\Sigma)$.  Its closed
norm balls are weakly compact in $H$.  Indeed, the corresponding
intertwiner balls are weak-operator compact, their defining equations being weak-operator closed, and
\[
 \langle j_\Sigma(T),\eta\rangle
 =\langle T\Omega_{12},Y_{\mathbb D\setminus\mathring D_3}^*\eta\rangle
\]
is weak-operator continuous. In particular these balls are norm
closed in $H$.

The second fact is density.  The general argument is short: let
$M$ act standardly on $K$ with cyclic separating vector $\xi$, and
realize a normal representation as $p(K\otimes\ell^2(J))$, where
$p\in M'\bar\otimes B(\ell^2(J))$. The bounded intertwiners
\[
 T_{a',j}\zeta=p(a'\zeta\otimes e_j),\qquad a'\in M',
\]
have dense images of $\xi$, since $M'\xi$ is dense in $K$.
We apply this to $M_\Sigma,K_\Sigma,\Omega_{12}$ and then use the
dense range of the annulus map.

We can now produce the vacuum vector.  Suppose first that
$\Sigma\subset\mathring{\mathbb D}$.  After a disc automorphism we
may assume that $0$ lies in its interior.
We choose regular stars $\Sigma_0,\Sigma_1$ around $0$ with
\[
 e^{it}\Sigma_0\subset\mathring\Sigma_1,
 \qquad e^{it}\Sigma_1\subset\mathring\Sigma
 \qquad(t\in\mathbb T).
\]
By \eqref{eq:star-fixed-nesting} and rotation covariance,
Lemma~\ref{lem:three-space-average} applies to
$X(\Sigma_0),X(\Sigma_1),X(\Sigma)$. Density supplies
$\xi\in X(\Sigma_0)$ with $P_0\xi=\Omega$, since
$\ker L_0=\mathbb C\Omega$. Hence $\Omega\in X(\Sigma)$.
For a boundary star, choose an interior regular star inside it and
apply \eqref{eq:star-fixed-nesting}.

For completeness, we let $T_t$ be the unique intertwiner representing
$e^{itL_0}\xi$ in the chosen presentation of the outer star. The
lemma bounds $\|T_t\|$ uniformly. On this bounded ball, $j_\Sigma$
is a continuous injection from a weak-operator compact space into
the weak Hilbert topology, and hence a homeomorphism onto its
image. Thus $t\mapsto T_t$ is weak-operator continuous. Its
weak-operator integral $T_{\mathrm{av}}$ is bounded, remains an
intertwiner, and satisfies
$j_\Sigma(T_{\mathrm{av}})=P_0\xi$.
\end{proof}

\begin{proof}[Proof of Theorem~\ref{thm:trace-class}]
Proposition~\ref{prop:star-vacuum} supplies the vacuum intertwiner
in \cite[Theorem~3.6]{HT26}. Using the annulus and worm identities
of Lemma~\ref{lem:vacuum-annulus-action}, that theorem gives the
bounded sewing map
\[
 Y:H\otimes_2H\longrightarrow H
\]
for two disjoint subdiscs. It remains to recall the final reflection argument.
We choose $r,s>0$ and real $z$ with $r+s<z<1-r$, and let the two
embeddings be $f(w)=rw+z$ and $g(w)=sw$. If $\Theta$ is modular
conjugation for the upper semicircle, the identity
\cite[Section~4, (28)--(29)]{HT26} is
\[
 \langle Y(\Theta\eta\otimes\xi),\Omega\rangle
 =\langle\xi,Y_k\eta\rangle,
 \qquad k(w)=\frac{s}{rw+z}.
\]
It is first proved on the dense vectors supplied by the sewing construction
in \cite{HT26} and then extends by boundedness. Since $Y$ is bounded on the Hilbert tensor product,
$Y^*\Omega$ identifies $Y_k$ with a Hilbert--Schmidt operator.
The round disc $k(\mathbb D)$ can be sent to $t\mathbb D$ by a
disc automorphism. Therefore $Y_k=U_1t^{L_0}U_2$, up to a nonzero
scalar, with $U_j$ unitary. With $r,z$ fixed, letting $s$ increase
to $z-r$ gives $t\uparrow1$. Thus $t^{L_0}$ is Hilbert--Schmidt
for $t$ arbitrarily close to one.

For $0<q<t<1$, the operator
$q^{L_0}=(q/t)^{L_0}t^{L_0}$ is also Hilbert--Schmidt, since
$L_0\ge0$. Finally
$q^{L_0}=(\sqrt q)^{L_0}(\sqrt q)^{L_0}$ is trace class.
Taking $q=e^{-\beta}$ proves the theorem.
\end{proof}

\section*{Acknowledgements}
OpenAI's ChatGPT helped in writing the appendix, which records the
author's effort to understand the results of \cite{HT26} that enter the
proof of Theorem~\ref{th:finite}, and in the preliminary exploration of
proofs.  The author is responsible for the mathematical content.

\end{document}